\documentclass[a4paper,11pt]{article}
\usepackage{pos}
\usepackage{mathtools}
\usepackage{microtype}
\usepackage{placeins}
\usepackage{booktabs}

\graphicspath{{figures/}}

\title{Tensor network study of confining flux tubes and effective strings in
$(2+1)$D compact $\mathrm{U}(1)$ gauge theory}
\ShortTitle{Confining flux tubes in compact $\mathrm{U}(1)$ with tensor networks}
\hypersetup{
 allcolors=black,
 pdftitle={Confining flux tubes in (2+1)D compact U(1) gauge theory},
 pdfauthor={Alessio Negro, Carsten Urbach, Lorenzo Verzichelli},
 pdfsubject={Lattice 2026 proceedings}
}

\author*[a,b]{Alessio Negro}
\author[a,b]{Carsten Urbach}
\author[c,d]{Lorenzo Verzichelli}

\affiliation[a]{Helmholtz-Institut f\"ur Strahlen- und Kernphysik,
University of Bonn, Nussallee 14-16, 53115 Bonn, Germany}
\affiliation[b]{Bethe Center for Theoretical Physics, University of Bonn,
Nussallee 12, 53115 Bonn, Germany}
\affiliation[c]{Department of Physics, University of Turin and INFN, Turin,
Via Pietro Giuria 1, I-10125 Turin, Italy}
\affiliation[d]{Fakult\"at f\"ur Physik, Universit\"at Bielefeld, Universit\"atsstrasse 25, 33615 Bielefeld, Germany}

\emailAdd{alessio.negro@hiskp.uni-bonn.de}
\emailAdd{urbach@hiskp.uni-bonn.de}
\emailAdd{lorenzo.verzichelli@unito.it}

\abstract{We investigate the static properties of confining flux tubes in
$(2+1)$D compact $\mathrm{U}(1)$ lattice gauge theory using matrix product
states in a dual formulation using a truncated local basis of single plaquette states.  We present results for the static interquark potential, the transverse electric flux
profile, and the flux tube's entanglement entropy. The results for the confining potential and for the transverse profile of the confining flux tube show remarkable agreement with effective string theory predictions from standard compact $\mathrm{U}(1)$ literature. Potential and profile broadening fits yield comparable measurements of the velocity of transverse fluctuations on the string, and fits to the flux tube's entanglement entropy yield a central charge of order one.}

\FullConference{The 43rd International Symposium on Lattice Field Theory (Lattice 2026)\\
26 July--1 August 2026\\
University of Maryland, College Park, USA}

\begin{document}
\maketitle

\section{Introduction}
\label{sec:introduction}

Compact $\mathrm{U}(1)$ lattice gauge theory in $(2+1)$D provides a
setting to study confinement and flux tube properties, and a testing ground
for effective string theory (EST) predictions. Monopole proliferation generates
an energy gap $\Delta_\gamma$ and a
nonzero string tension $\sigma$, with the peculiar feature that
$\Delta_\gamma/\sqrt{\sigma}\to0$ in the continuum limit, unlike in non-Abelian
$\mathrm{SU}(N)$ Yang--Mills theories, where the ratio tends to a constant value~\cite{Polyakov:1976fu}.
In $(2+1)$D, fluctuations of a single transverse string mode give rise to both the L\"uscher correction to the potential and the logarithmic broadening of the flux tube~\cite{DiMarcantonio:2025cmf}.
In compact $\mathrm{U}(1)$, where a unit of electric flux carries no internal color degeneracy, the excess entanglement across the tube~\cite{Amorosso:2024leg} offers a further test of this description.

Recent studies of $(2+1)$D $\mathbb{Z}_2$ gauge theories have resolved the L\"uscher correction with tensor networks and directly imaged transverse string fluctuations on a quantum processor~\cite{DiMarcantonio:2025cmf,Cochran:2024rwe}.
In compact $\mathrm{U}(1)$, matrix product states (MPS)~\cite{Buyens:2013yza,Negro:2026bfc} give access to the ground states with and without static charges, allowing a test of whether the same string fluctuations account for the correction to the potential, the broadening of the flux tube and the excess entanglement across its midpoint.

The arbitrary multiplicative scale of the Hamiltonian fixes the unit of measure of all the energies that we can extract from its spectrum. We write this unit as $c_0/a$, where $a$ is the lattice spacing and the bare speed of light $c_0$ sets the time unit (we set $\hbar=1$). In particular, the dimensionless numerical results for the string tension will be $a^2\sigma/c_0$.

Even the dimensionless coefficient of the L\"uscher term is affected by this choice of units: a factor $v_s/c_0$ appears to multiply it. We interpret $v_s$ as the speed of long-wavelength transverse waves along the string\footnote{Note that at finite lattice spacing $v_s$ can differ from the bulk speed of light~\cite{Steffens:2026doc,Hamer:1993db}.} and we compare its value extracted from the inter-quark potential to that independently obtained from the logarithmic broadening of the flux tube.

\section{Hamiltonian and tensor network setup}
\label{sec:setup}
\begingroup
\hypersetup{citecolor=black}

We consider a $\mathrm{U}(1)$ gauge theory on an $N_x\times N_y$ rectangular lattice with open boundary conditions in both spatial directions. Gauss's law leaves one integer degree of freedom for each of the
$(N_x-1)(N_y-1)$ plaquettes.  The dual
$\mathrm{U}(1)$ gauge Hamiltonian in $(2+1)$D reads~\cite{Kogut:1974ag,Negro:2026bfc}
\begin{equation}
 \hat{\mathcal H}_{\mathrm{dual}}
 =\frac{c_0}{a}\biggl[\frac{g^2}{2}\sum_{\mathbf{x},i}
 \left(\hat L_{\mathbf{x}}-\hat L_{\mathbf{x}+a\mathbf{i}}
       +n_{\mathbf{x},i}^{(\gamma)}\right)^2
 +\frac{1}{2g^2}\sum_{\mathbf{x}}
 \left(2-\hat P_{\mathbf{x}}-\hat P_{\mathbf{x}}^\dagger\right)\biggr],
 \label{eq:dualH}
\end{equation}
where $\mathbf{x}$ labels plaquettes, i.e. sites of the dual lattice.
The first sum in the Hamiltonian is the electric interaction between neighboring plaquettes; the second is the magnetic energy and acts locally on each plaquette.
$\hat L_{\mathbf{x}}$ is the dual electric operator and $\hat P_{\mathbf{x}}$ the plaquette operator.
On boundary links we set $\hat L=0$ on the exterior side, which physically means that we do not allow electric flux to flow into or outside of the lattice. In the vacuum sector $n^{(\gamma)}=0$, and the electric flux on a link is the oriented difference of the dual electric operators on its two adjacent plaquettes. To study a string between two static charges, we add a fixed background field $n^{(\gamma)}$ to this link flux. We choose it to carry one unit of flux along a straight path $\gamma$ from the positive charge to the negative charge and to vanish elsewhere. The incoming and outgoing background flux cancel at every intermediate vertex, as required by Gauss law. To represent operators, we use as a local basis the lowest $\Lambda$ eigenstates of the Hamiltonian of a single plaquette system, following Ref.~\cite{Jakobs:2025zcv}.
The operators $\hat L$, $\hat L^2$ and $\hat P$ are projected separately
onto this basis. We retain $\Lambda=5$ states for the principal results and
$\Lambda=7$ to check truncation effects.

The MPS site corresponding to plaquette $(x,y)$ has index $i_{\mathrm{MPS}}=(x-1)(N_y-1)+y$, where $1\leq x<N_x$ and $1\leq y<N_y$. We compute ground states using the ITensor implementation of the density matrix renormalization group (DMRG)~\cite{White:1992zz,Fishman:2020gel}, using an energy tolerance of $10^{-7}$ and a final SVD cutoff of $10^{-9}$.

Given $N$ data points $(x_i,y_i)$ and a function $f(x;\boldsymbol\theta)$ with $p$ parameters, we determine the best fit of $f$ to the data by minimizing $\sum_i r_i(\boldsymbol\theta)^2$ with equal weights, where $r_i(\boldsymbol\theta)=y_i-f(x_i;\boldsymbol\theta)$.
    To estimate the fit errors, we assign each point the same uncertainty $s$, with $s^2=\sum_i r_i(\hat{\boldsymbol\theta})^2/(N-p)$, which gives $\chi^2 /  \mathrm{dof}=1$.
We propagate this uncertainty to the parameters using the derivatives $J_{i\alpha}=\partial f(x_i;\boldsymbol\theta)/\partial\theta_\alpha$ evaluated at the best fit.
To first order, the parameter covariance is $C=s^2(J^{\mathsf T}J)^{-1}$, and the error we quote on $\hat\theta_\alpha$ is $\sqrt{C_{\alpha\alpha}}$.
\par\endgroup

\section{Effective string theory}
\label{sec:est}
\begingroup
\hypersetup{citecolor=black}

A long flux tube can be described by a fluctuating string joining two static sources separated by a distance $R$.
In $(2+1)$D, at leading order, the Effective String Theory (EST) for the flux
tube is the free theory of one scalar field~\cite{Aharony:2013ipa}. When the length of the flux tube is reduced
to approach physical scales of the theory, further corrections need to be included until
the effective description eventually breaks down. In ordinary non-Abelian theories
these corrections are predicted by the Nambu--Got\=o EST up to a remarkably high order in the expansion in inverse string length~\cite{Aharony:2013ipa}.
In compact $\mathrm{U}(1)$ gauge theory, the string also couples to the lightest bulk excitation, a glueball odd under charge conjugation.
At weak coupling this mode is the massive dual photon~\cite{Aharony:2024ctf}.

The fluctuations of the string in the EST description are responsible for the corrections to the 
linearly rising static potential~\cite{Luscher:1980fr}, the logarithmic broadening of the flux tube~\cite{Luscher:1980iy},
and its entanglement~\cite{Calabrese:2004eu}. Hence, these properties can be predicted in EST for long flux tubes.
\par\endgroup

\section{Static potential}
\label{sec:energy}

\begin{figure}[!htbp]
\centering
\includegraphics[width=\textwidth]{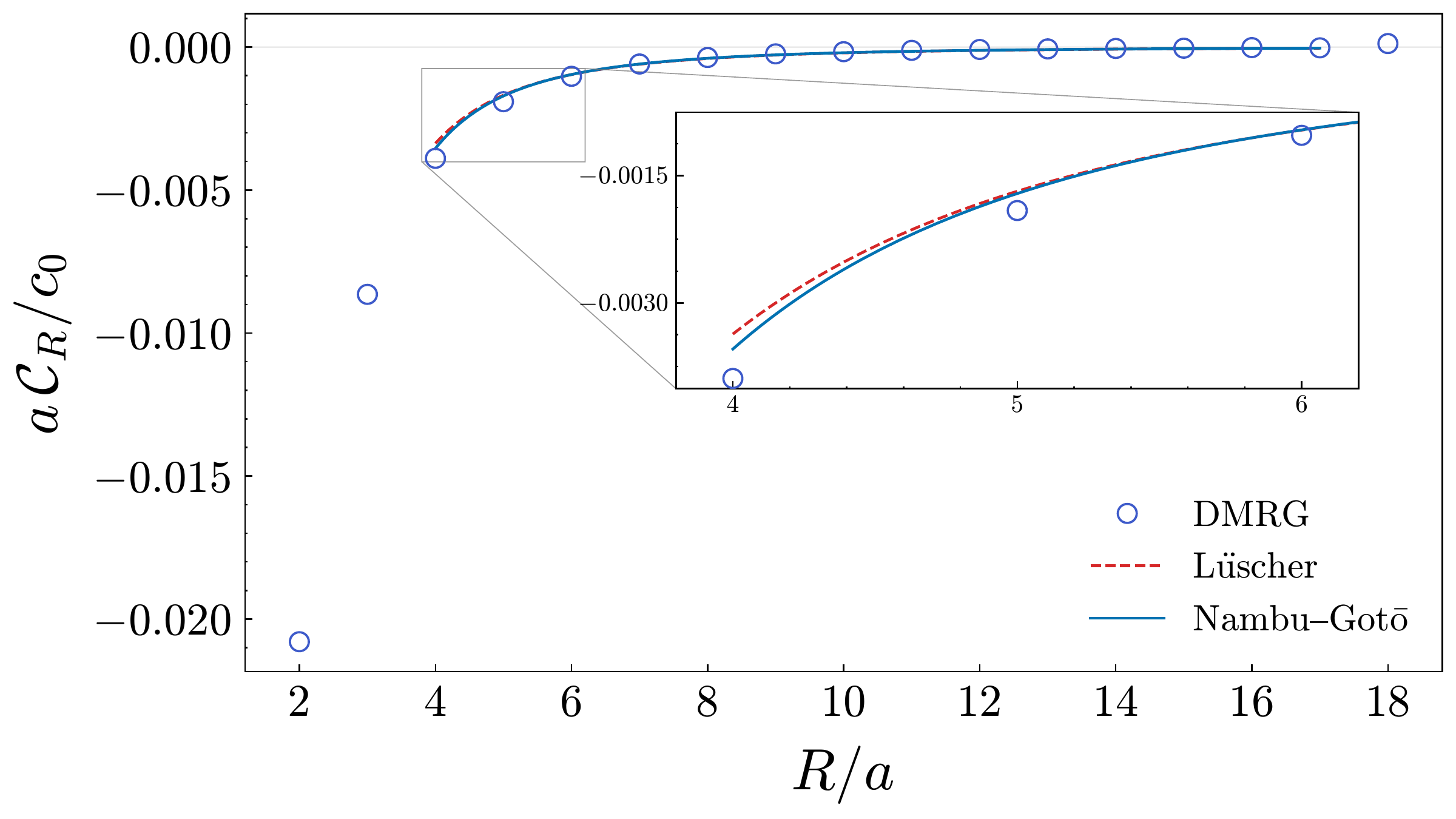}
\caption{Centered second differences $a\,\mathcal C_R/c_0$ [Eq.~\eqref{eq:potential_curvature}], $2\le R/a\le18$, at $g^2=0.9$, $N_x\times N_y=25\times8$, $\Lambda=5$,
SVD cutoff $10^{-9}$. Fits to $V(R)$ over $3\le R/a\le18$ (Table~\ref{tab:potentialfits}) give both curves for $4\le R/a\le17$.}
\label{fig:potential}
\end{figure}
At large charge separation, EST describes corrections to linear confinement
due to transverse fluctuations of the flux tube. Expanding the square root
of the Nambu--Got\={o} (NG) potential to first order gives the L\"uscher term, i.e.
the leading $1/R$ correction~\cite{Luscher:1980fr}. In $(2+1)$D the string has one massless transverse mode. For an open string having both ends fixed, the low momentum standing waves have frequencies $\omega_n\simeq v_s n\pi/R$, with $v_s$ the speed of transverse fluctuations of the string. The Casimir energy of these modes gives the term $-\pi v_s/(24R)$~\cite{Luscher:1980fr,DiMarcantonio:2025cmf}.
We compare the L\"uscher form with the NG expression,
\begin{equation}
 V_{\mathrm{L}}(R)=V_0+\sigma R-\frac{\pi v_s}{24R},
 \qquad
 V_{\mathrm{NG}}(R)=V_0+\sigma R
 \sqrt{1-\frac{\pi v_s}{12\sigma R^2}}.
\label{eq:potential_est}
\end{equation}
Here $\sigma$ is the string tension and $V_0$ an additive constant. We estimate $v_s$ by fitting each expression to the measured $V(R)$.

The potential is a difference of ground state energies; to isolate and visualize EST corrections we evaluate its second difference, which cancels constant and linear terms exactly. In practice, we compute
\begin{equation}
 V(R)=E_{Q\bar Q}(R)-E_0,
 \qquad
 \mathcal C_R=V(R+a)-2V(R)+V(R-a).
\label{eq:potential_curvature}
\end{equation}
\begin{table}[!htbp]
\centering
\begin{tabular}{lccc}
\toprule
Fit & $R/a$ & $a^2\sigma/c_0$ & $v_s/c_0$ \\
\midrule
L\"uscher & $3$--$18$ & $0.228502(30)$ & $0.772(14)$ \\
NG form & $3$--$18$ & $0.228531(24)$ & $0.742(11)$ \\
\bottomrule
\end{tabular}
\caption{Fits of Eq.~\eqref{eq:potential_est} to $V(R)$ at $g^2=0.9$,
$25\times8$, $\Lambda=5$.}
\label{tab:potentialfits}
\end{table}
\FloatBarrier
The second difference removes the linear potential. Both fits in Table~\ref{tab:potentialfits} follow the measured curvature towards zero for $4\le R/a\le17$.
The last point in Figure~\ref{fig:potential}, $\mathcal C_{18a}$, uses $V(19a)$, with one charge only $2a$ from the boundary.
We attribute its positive sign to boundary effects and omit larger separations.
For $3\le R/a\le18$ the L\"uscher form suffices to describe $aV/c_0$ within $4.0\times10^{-4}$. NG lowers this maximum residual to $3.2\times10^{-4}$ with nearly identical string tension, while $v_s/c_0$ shifts from $0.772(14)$ to $0.742(11)$.

\section{Transverse profile of the flux tube}
\label{sec:profile}

\begin{figure}[!htbp]
\centering
\includegraphics[width=\textwidth]{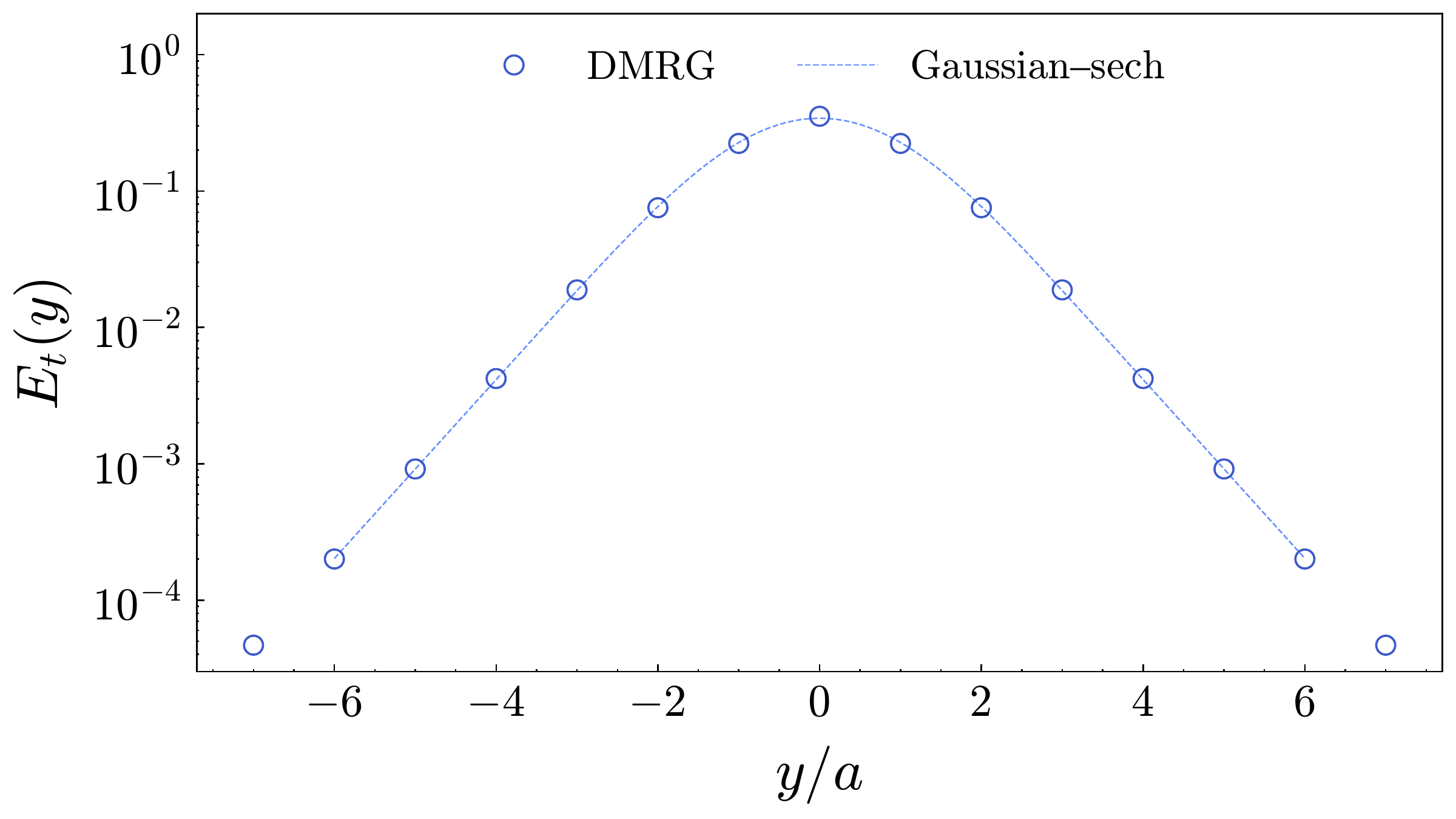}
\caption{Transverse electric flux profile on $15\times10$ at $g^2=0.9$ and
$R/a=7$, with $\Lambda=5$ and final SVD cutoff $10^{-9}$. The curve is a Gaussian--sech fit to $E_t(y;R)$,
Eq.~\eqref{eq:profile_convolution}, where the outermost point on each side is omitted from the fit.}
\label{fig:profile}
\end{figure}

The transverse fluctuations that give the L\"uscher term in the potential also broaden the flux tube. For a long string, EST predicts that its squared width at the midpoint grows logarithmically with the charge separation $R$~\cite{Luscher:1980iy}.
This growth has been observed in $\mathbb{Z}_2$ lattice gauge theory~\cite{Caselle:1995fh} and in a non-Abelian $\mathrm{SU}(2)$ quantum link model on the honeycomb lattice~\cite{Ludwig:2026gqf}.
In compact $\mathrm{U}(1)$, Euclidean simulations find the same logarithmic growth with a multiplicative coefficient that differs from the Nambu--Got\={o} prediction~\cite{Caselle:2016mqu}.
We measure the midpoint profile at transverse displacement $y$ from the charge axis by subtracting the vacuum contribution to the longitudinal electric field,
\begin{equation}
E_t(y;R)
=
\langle E_\parallel(x_{\mathrm{mid}},y)\rangle_{Q\bar Q}
-
\langle E_\parallel(x_{\mathrm{mid}},y)\rangle_0.
\label{eq:flux_profile}
\end{equation}
Ref.~\cite{Aharony:2024ctf} predicts exponential tails from the massive dual photon and a Gaussian center for sufficiently long strings.
Figure~\ref{fig:profile} compares the data with the Gaussian--sech convolution~\cite{Caselle:2026coc},
\begin{equation}
E_t(y;R)
=
A\int_{-\infty}^{\infty}du\,
e^{-u^2/(2s^2)}
\operatorname{sech}\!\left(\frac{y-u}{\lambda}\right).
\label{eq:profile_convolution}
\end{equation}
We fit $A$, the Gaussian width $s$ and the decay length $\lambda$ as free parameters, obtaining $a\mu_{\rm prof}=a/\lambda=1.5113(52)$. The largest fractional difference across the 13 fitted sites is at $y=0$, where the fit lies $3.3\%$ below the measured flux.

We use all 15 sites to compute the second moment and fit a logarithm in $R$ to the squared width~\cite{Luscher:1980iy},
\begin{equation}
w^2(R)=
\frac{\sum_y y^2 E_t(y;R)}
     {\sum_y E_t(y;R)},
\qquad
w^2(R)=
A_w+B_w\log\frac{R}{a}.
\label{eq:profile_second_moment}
\end{equation}
At $g^2=0.9$, the five widths at $R/a=1,3,5,7,9$ give $2\pi B_w/a^2=3.42(12)$. Using the leading EST relation $B_w=v_s/(2\pi\sigma)$ and the tension from the potential gives $v_s/c_0=0.782(28)$, comparable to Table~\ref{tab:potentialfits}.
The shortest strings may lie below the long string regime. Ref.~\cite{Caselle:2016mqu} also found logarithmic broadening at short separations.
\section{Flux tube entanglement}
\label{sec:entanglement}

\begin{figure}[!htbp]
\centering
\includegraphics[width=\textwidth]{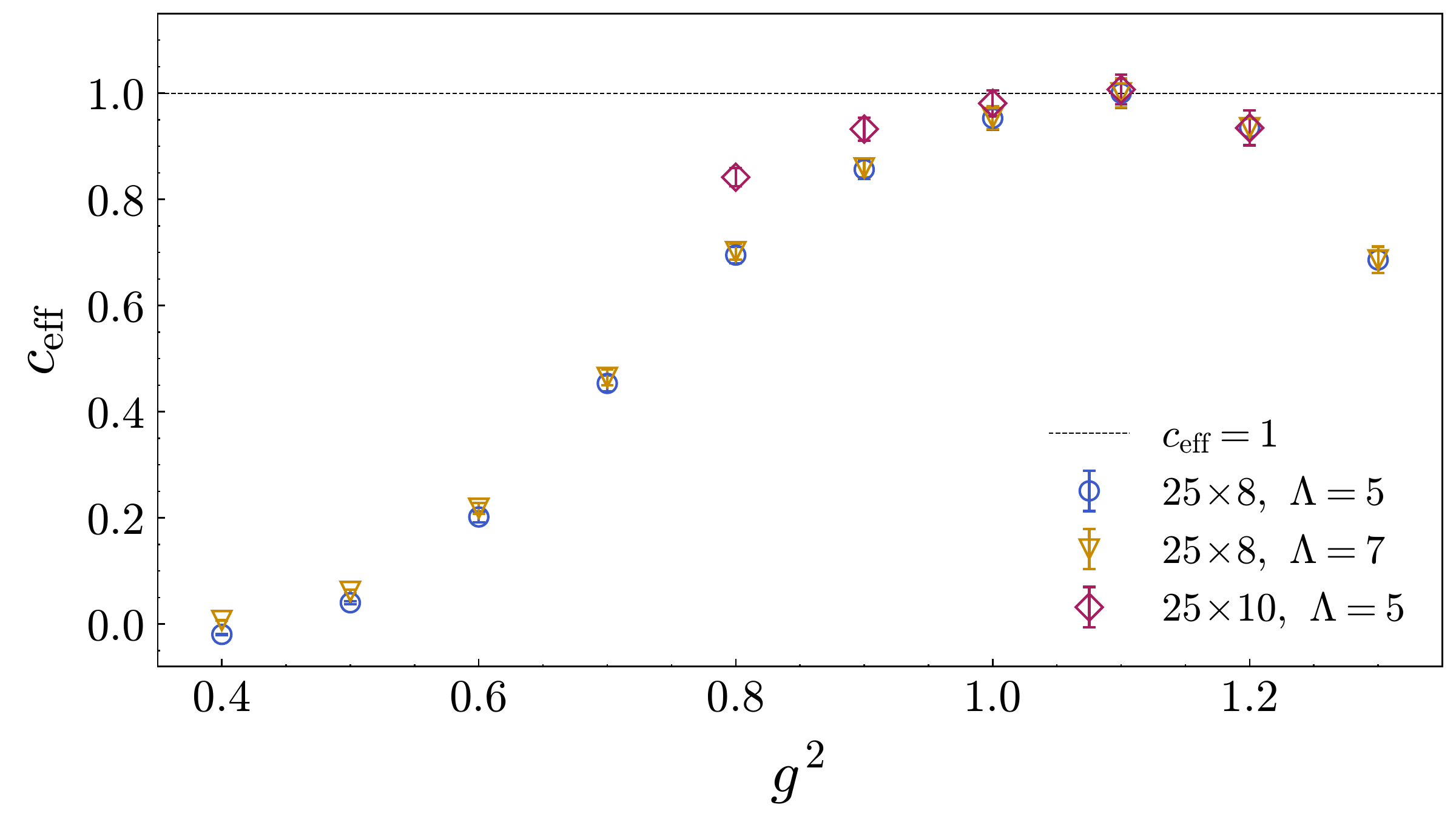}
\caption{$c_{\rm eff}$ extracted from fits to $\Delta S_1(R)$ at each
coupling, Eq.~\eqref{eq:cefffit}, over $4\leq R/a\leq10$.
The final SVD cutoff is $10^{-9}$ for $25\times8$ and $10^{-8}$ for
$25\times10$.}
\label{fig:entanglement}
\end{figure}

EST predicts $c=1$ for a long flux tube in $(2+1)$D, with one
massless boson describing its transverse fluctuations. The worldsheet
entropy at the midpoint of an open string then grows logarithmically with
$R$, with coefficient $1/6$~\cite{Calabrese:2004eu}.

We measure the entropy by cutting the MPS bond that separates whole plaquette columns to the left and right of the midpoint between the charges. This cut runs perpendicular to the string, dividing it in two equal parts, and fixes the subsystem algebra~\cite{Casini:2013rba}. From the normalized Schmidt
probabilities of the MPS, $p_\alpha=|s_\alpha|^2/\sum_\beta|s_\beta|^2$, we compute
the entropy and subtract its vacuum value,
\begin{equation}
 S_1=-\sum_\alpha p_\alpha\log p_\alpha,\qquad
 \Delta S_1=S_1^{Q\bar Q}-S_1^0.
 \label{eq:entropies}
\end{equation}
The cut lies between plaquette columns and crosses the string once. We use
the same cut and numerical settings for the vacuum, and average adjacent
midpoint cuts for odd $R/a$. To extract $c_{\rm eff}$, we fit $\Delta S_1(R)$ at each coupling over
$R/a=4,\ldots,10$ to
\begin{equation}
 \Delta S_1(R)=A_S+\frac{c_{\rm eff}}{6}\log\frac{R}{a},\qquad\text{with $A_S$ and $c_{\rm eff}$ free.}
 \label{eq:cefffit}
\end{equation}

Figure~\ref{fig:entanglement} shows that $c_{\rm eff}$ is close to one for $g^2$ between $0.9$ and $1.1$. At smaller $g^2$, the suppression of $c_{\rm eff}$ is consistent with the broader flux tube being constrained by the finite transverse size of the lattice. At larger $g^2$, the deviations may reflect lattice spacing effects. The agreement between $\Lambda=5$ and $7$ shows stability under local Hilbert space truncation.

\section{Conclusions and outlook}
\label{sec:conclusions}

In this work, we simulate compact $\mathrm{U}(1)$ lattice gauge theory in the Hamiltonian formulation using MPS. We compute flux tube observables, such as the static potential and transverse profile, and use them to test EST predictions, finding agreement with results in the $\mathrm{U}(1)$ literature. At $g^2=0.9$, fits to the potential and transverse broadening give $v_s/c_0$ between $0.74$ and $0.78$. The flux tube's midpoint entropy gives $c_{\rm eff}$ close to one for $g^2$ between $0.9$ and $1.1$. These results support an EST interpretation of the flux tube.

Further work will examine the dependence of entanglement on string length and cut position, its growth in real time, and dynamical properties such as the propagation of disturbances along the string.
Motivated by the dilogarithmic correction to the energy of a winding string~\cite{Aharony:2024ctf,Caselle:2025vhx}, we will use larger lattices at weaker coupling to search for a contribution from the massive dual photon to the static potential.

\acknowledgments

This project was funded by the Deutsche Forschungsgemeinschaft (DFG,
German Research Foundation) as part of the CRC 1639 NuMeriQS,
project no.\ 511713970.
The authors gratefully acknowledge access to the Marvin cluster of the
University of Bonn.
The work of L.~V. is partially supported by the Simons Foundation grant 994300 
(Simons Collaboration on Confinement and QCD Strings) and partially by the 
W\"ubben Stiftung Wissenschaft.

\bibliographystyle{JHEP}
\bibliography{bibliography}

@article{Polyakov:1976fu,
    author = "Polyakov, Alexander M.",
    title = "{Quark Confinement and Topology of Gauge Groups}",
    reportNumber = "NORDITA-76/33",
    doi = "10.1016/0550-3213(77)90086-4",
    journal = "Nucl. Phys. B",
    volume = "120",
    pages = "429--458",
    year = "1977"
}

@article{DiMarcantonio:2025cmf,
    author = "Di Marcantonio, Francesco and Pradhan, Sunny and Vallecorsa, Sofia and Ba{\~n}uls, Mari Carmen and Rico Ortega, Enrique",
    title = "{Roughening and dynamics of an electric flux string in a (2+1)D lattice gauge theory}",
    eprint = "2505.23853",
    archivePrefix = "arXiv",
    primaryClass = "hep-lat",
    reportNumber = "CERN-TH-2025-105",
    doi = "10.1038/s42005-026-02659-8",
    journal = "Commun. Phys.",
    volume = "9",
    number = "1",
    pages = "171",
    year = "2026"
}

@article{Cochran:2024rwe,
    author = "Cochran, Tyler A. and others",
    title = "{Visualizing dynamics of charges and strings in (2 + 1)D lattice gauge theories}",
    eprint = "2409.17142",
    archivePrefix = "arXiv",
    primaryClass = "quant-ph",
    doi = "10.1038/s41586-025-08999-9",
    journal = "Nature",
    volume = "642",
    number = "8067",
    pages = "315--320",
    year = "2025"
}

@article{Amorosso:2024leg,
    author = "Amorosso, Rocco and Syritsyn, Sergey and Venugopalan, Raju",
    title = "{Entanglement entropy of a color flux tube in (2+1)D Yang-Mills theory}",
    eprint = "2410.00112",
    archivePrefix = "arXiv",
    primaryClass = "hep-lat",
    doi = "10.1007/JHEP12(2024)177",
    journal = "JHEP",
    volume = "12",
    pages = "177",
    year = "2024"
}

@article{Buyens:2013yza,
    author = "Buyens, Boye and Haegeman, Jutho and Van Acoleyen, Karel and Verschelde, Henri and Verstraete, Frank",
    title = "{Matrix product states for gauge field theories}",
    eprint = "1312.6654",
    archivePrefix = "arXiv",
    primaryClass = "hep-lat",
    doi = "10.1103/PhysRevLett.113.091601",
    journal = "Phys. Rev. Lett.",
    volume = "113",
    pages = "091601",
    year = "2014"
}

@article{Kogut:1974ag,
    author = "Kogut, John B. and Susskind, Leonard",
    title = "{Hamiltonian Formulation of Wilson's Lattice Gauge Theories}",
    reportNumber = "Print-74-1186 (CORNELL)",
    doi = "10.1103/PhysRevD.11.395",
    journal = "Phys. Rev. D",
    volume = "11",
    pages = "395--408",
    year = "1975"
}

@article{Negro:2026bfc,
    author = "Negro, Alessio and Rosanowski, Emil Otis and Funcke, Lena and Jakobs, Timo and Jansen, Karl and Ludwig, Paul and Urbach, Carsten",
    title = "{A Finite-Volume Scheme for the Continuum Extrapolation of Lattice Step-Scaling in (2+1)D Hamiltonian U(1) Gauge Theory}",
    eprint = "2606.20029",
    archivePrefix = "arXiv",
    primaryClass = "hep-lat",
    month = "6",
    year = "2026"
}

@article{Jakobs:2025zcv,
    author = "Jakobs, Timo and Garofalo, Marco and Hartung, Tobias and Jansen, Karl and Ludwig, Paul and Ostmeyer, Johann and Romiti, Simone and Urbach, Carsten",
    title = "{A comprehensive stress test of truncated Hilbert space bases against Green{\textquoteright}s function Monte Carlo in U(1) lattice Gauge theory}",
    eprint = "2510.27611",
    archivePrefix = "arXiv",
    primaryClass = "hep-lat",
    doi = "10.1140/epjc/s10052-026-15753-6",
    journal = "Eur. Phys. J. C",
    volume = "86",
    number = "6",
    pages = "637",
    year = "2026"
}

@article{White:1992zz,
    author = "White, Steven R.",
    title = "{Density matrix formulation for quantum renormalization groups}",
    doi = "10.1103/PhysRevLett.69.2863",
    journal = "Phys. Rev. Lett.",
    volume = "69",
    pages = "2863--2866",
    year = "1992"
}

@article{Fishman:2020gel,
    author = "Fishman, Matthew and White, Steven R. and Stoudenmire, E. Miles",
    title = "{The ITensor Software Library for Tensor Network Calculations}",
    eprint = "2007.14822",
    archivePrefix = "arXiv",
    primaryClass = "cs.MS",
    doi = "10.21468/SciPostPhysCodeb.4",
    journal = "SciPost Phys. Codebases",
    pages = "4",
    year = "2022"
}

@article{Aharony:2013ipa,
    author = "Aharony, Ofer and Komargodski, Zohar",
    title = "{The Effective Theory of Long Strings}",
    eprint = "1302.6257",
    archivePrefix = "arXiv",
    primaryClass = "hep-th",
    reportNumber = "WIS-01-13-FEB-DPPA",
    doi = "10.1007/JHEP05(2013)118",
    journal = "JHEP",
    volume = "05",
    pages = "118",
    year = "2013"
}

@article{Luscher:1980fr,
    author = "L{\"u}scher, M. and Symanzik, K. and Weisz, P.",
    title = "{Anomalies of the Free Loop Wave Equation in the WKB Approximation}",
    reportNumber = "DESY-80-31",
    doi = "10.1016/0550-3213(80)90009-7",
    journal = "Nucl. Phys. B",
    volume = "173",
    pages = "365",
    year = "1980"
}

@article{Luscher:1980iy,
    author = "L{\"u}scher, M. and M{\"u}nster, G. and Weisz, P.",
    title = "{How Thick Are Chromoelectric Flux Tubes?}",
    reportNumber = "DESY-80-63",
    doi = "10.1016/0550-3213(81)90151-6",
    journal = "Nucl. Phys. B",
    volume = "180",
    pages = "1--12",
    year = "1981"
}

@article{Calabrese:2004eu,
    author = "Calabrese, Pasquale and Cardy, John L.",
    title = "{Entanglement entropy and quantum field theory}",
    eprint = "hep-th/0405152",
    archivePrefix = "arXiv",
    doi = "10.1088/1742-5468/2004/06/P06002",
    journal = "J. Stat. Mech.",
    volume = "0406",
    pages = "P06002",
    year = "2004"
}

@article{Aharony:2024ctf,
    author = "Aharony, Ofer and Barel, Netanel and Sheaffer, Tal",
    title = "{Effective strings in QED$_{3}$}",
    eprint = "2412.01313",
    archivePrefix = "arXiv",
    primaryClass = "hep-th",
    doi = "10.1007/JHEP03(2025)143",
    journal = "JHEP",
    volume = "03",
    pages = "143",
    year = "2025"
}

@article{Caselle:2025vhx,
    author = "Caselle, M. and Mariani, A.",
    title = "{The finite temperature ground state energy of the confining string in three-dimensional U(1) gauge theory}",
    eprint = "2503.05354",
    archivePrefix = "arXiv",
    primaryClass = "hep-lat",
    doi = "10.1007/JHEP06(2025)010",
    journal = "JHEP",
    volume = "06",
    pages = "010",
    year = "2025"
}

@article{Caselle:1995fh,
    author = "Caselle, M. and Gliozzi, F. and Magnea, Ulrika and Vinti, S.",
    title = "{Width of long color flux tubes in lattice gauge systems}",
    eprint = "hep-lat/9510019",
    archivePrefix = "arXiv",
    reportNumber = "DFTT-46-95",
    doi = "10.1016/0550-3213(95)00639-7",
    journal = "Nucl. Phys. B",
    volume = "460",
    pages = "397--412",
    year = "1996"
}

@article{Caselle:2016mqu,
    author = "Caselle, Michele and Panero, Marco and Vadacchino, Davide",
    title = "{Width of the flux tube in compact U(1) gauge theory in three dimensions}",
    eprint = "1601.07455",
    archivePrefix = "arXiv",
    primaryClass = "hep-lat",
    doi = "10.1007/JHEP02(2016)180",
    journal = "JHEP",
    volume = "02",
    pages = "180",
    year = "2016"
}

@article{Caselle:2026coc,
    author = "Caselle, Michele and Cellini, Elia and Nada, Alessandro and Panfalone, Dario and Verzichelli, Lorenzo",
    title = "{Intrinsic width of the flux tube as a tool to explore confining mechanisms in lattice gauge theories}",
    eprint = "2601.19520",
    archivePrefix = "arXiv",
    primaryClass = "hep-lat",
    doi = "10.1007/JHEP07(2026)027",
    journal = "JHEP",
    volume = "07",
    pages = "027",
    year = "2026"
}

@article{Casini:2013rba,
    author = "Casini, Horacio and Huerta, Marina and Rosabal, Jose Alejandro",
    title = "{Remarks on entanglement entropy for gauge fields}",
    eprint = "1312.1183",
    archivePrefix = "arXiv",
    primaryClass = "hep-th",
    doi = "10.1103/PhysRevD.89.085012",
    journal = "Phys. Rev. D",
    volume = "89",
    number = "8",
    pages = "085012",
    year = "2014"
}

@article{Ludwig:2026gqf,
    author = "Ludwig, Paul and Jakobs, Timo and Urbach, Carsten",
    title = {{Scaling and L{\"u}scher term in a non-Abelian (2+1)d SU(2) quantum link model}},
    eprint = "2602.23213",
    archivePrefix = "arXiv",
    primaryClass = "hep-lat",
    doi = "10.1140/epjc/s10052-026-15945-0",
    journal = "Eur. Phys. J. C",
    volume = "86",
    number = "7",
    pages = "764",
    year = "2026"
}

@article{Steffens:2026doc,
    author = "Steffens, Fernanda and Urbach, Carsten",
    title = "{Symanzik Effective Hamiltonian for Lattice Quantum Field Theories}",
    eprint = "2611.12520",
    archivePrefix = "arXiv",
    primaryClass = "hep-lat",
    month = "11",
    year = "2026"
}

@article{Hamer:1993db,
    author = "Hamer, C. J. and Zheng, W. H.",
    title = "{Weak coupling expansions and an effective Lagrangian for compact U(1) lattice gauge theory in (D+1)-dimensions}",
    doi = "10.1103/PhysRevD.48.4435",
    journal = "Phys. Rev. D",
    volume = "48",
    pages = "4435--4449",
    year = "1993"
}

\end{document}